\documentclass[
  prd,
  aps,
  twocolumn,
  superscriptaddress,
  floatfix,
  nofootinbib,
  amsmath,
  amssymb,
  preprintnumbers,
  10pt
]{revtex4-1}

\usepackage{graphicx}
\usepackage{dcolumn}
\usepackage{verbatim}
\usepackage{bm}
\usepackage{todonotes}
\usepackage{lmodern}

\usepackage{tikz}
\usepackage{pgfplots}
 \usepackage{amsmath,mathrsfs,graphicx,placeins,float}
 \usepackage{booktabs}
 \usepackage{multirow}
 \usepackage{pstricks}
\usepackage[caption=false]{subfig}
\usepackage{graphicx} 
\usepackage{comment}
\usepackage{amsmath,amsfonts,amssymb,mathrsfs,graphicx,epstopdf,placeins,float,comment} \usepackage[T1]{fontenc} \usepackage{xcolor} \usepackage{cancel} 
\pgfplotsset{compat=newest,every axis plot/.append style={line width=1pt}}
\usepackage[
  colorlinks=true,
  linktocpage=true,
  linkcolor=cyan,
  citecolor=cyan,
  urlcolor=blue
]{hyperref}

\hypersetup{
  colorlinks=true,
  citecolor=cyan,
  linkcolor=cyan,
  urlcolor=blue
}
\usepackage{tabularx}

\usepackage[compat=1.1.0]{tikz-feynman}
\usetikzlibrary{positioning}
\usetikzlibrary{positioning}

\tikzfeynmanset{
  graviton/.style={
    boson,
    double,
    double distance=1.0pt
  }
}

\definecolor{lightgray}{gray}{0.9}
\definecolor{Amber}{rgb}{1.0, 0.75, 0.0}
\definecolor{blizzardblue}{rgb}{0.67, 0.9, 0.93}

\begin{document}

\frenchspacing

\title{Coherent Krylov Transfer and Helicity Asymmetry of Primordial Majorana Pairs}

\author{Ai-chen Li}
\email{alexkenlee@163.com}
\affiliation{Zhejiang Key Laboratory of Extreme Universe, Institute of Fundamental Physics and Quantum Technology,Department of Physics, School of Physical Science and Technology, Ningbo University, Ningbo, Zhejiang 315211, China}

\author{Han-Qing Shi}
\email{hqshi@bjut.edu.cn}
\affiliation{School of Physics and Optoelectronic Engineering, Beijing University of Technology}

\author{Keyun Wu}
\email{keyunwu@fqa.ub.edu}
\affiliation{Zhejiang Key Laboratory of Extreme Universe, Institute of Fundamental Physics and Quantum Technology,Department of Physics, School of Physical Science and Technology, Ningbo University, Ningbo, Zhejiang 315211, China}

\begin{abstract}
	We study coherent transfer and helicity asymmetry of primordial
	Majorana pairs during slow roll inflation. We combine a finite
	Krylov basis with the Bloch representation to visualize their
	evolution. Direct helicity projections of the field and its conjugate
	momentum give the quadratic Hamiltonian without a mode expansion.
	We choose a canonical vacuum as the initial state. Fermion parity
	and Pauli exclusion allow only the vacuum and one pair in each
	momentum and helicity sector. These states form a fixed Krylov
	basis. Two complex amplitudes describe the evolution driven by
	cosmological redshift. They determine the Krylov weights, coherence,
	and probability currents. Mass and axial coupling control the
	helicity contrast. Heavy masses suppress complexity differences
	in the explored regime. For light fields, accumulated phases make
	the coupling response nonmonotonic. At late times, both helicities
	approach the same eigenfrequency. Their orbit offsets and transfer
	amplitudes can still differ because of their earlier evolution.
	For heavy fields, occupation probabilities vary little while the
	relative phase rotates rapidly and probability currents reverse.
	These trajectories reveal coherent quantum dynamics that
	occupation probabilities and instantaneous spectra alone cannot
	resolve.
\end{abstract}

\maketitle

\tableofcontents

\section{Introduction}
\label{Intr}

Krylov complexity measures the spread of an evolving operator or state
over an orthonormal basis generated from a chosen seed by its dynamics
\cite{Parker:2018yvk,Balasubramanian:2022tpr}.
It has linked operator growth to quantum chaos, given geometric
descriptions of coherent-state evolution, and provided probes of
topological transitions
\cite{Parker:2018yvk,Caputa:2021geometry,Caputa:2022fdu}.
Applications now extend to quantum field theory, holography, and
nonequilibrium many-body dynamics
\cite{Dymarsky:2021bjq,Avdoshkin:2022xuw,Nandy:2024review}.
Krylov methods also describe particle production near black hole
horizons \cite{Li:2026oxy}. In cosmology, bosonic
constructions describe state spreading for scalar perturbations
and spectator fields in a two-mode Krylov basis
\cite{Adhikari:2022oxr}.
Fermions in expanding Friedmann--Lema\^itre--Robertson--Walker
(FLRW) spacetimes provide a complementary setting, from gravitational
particle creation \cite{Parker:1971creation,Chung:2011production}
and Pauli-limited preheating
\cite{Greene:1998preheating,Greene:2000ew} to
gravitational dark-matter production
\cite{Ema:2019gravitational,Belfiglio:2025spectator}.
Axion couplings can bias fermion helicities, support leptogenesis,
and source inflaton fluctuations
\cite{Adshead:2015kza,Adshead:2015leptogenesis,Adshead:2018phenomenology,Roberts:2021reviving}.
Produced fermions can also source gravitational waves
\cite{Adshead:2019aac}.
Adiabatic regularization provides renormalized observables for
fermion fields \cite{Landete:2013lpa}.
Related work uses fermionic entanglement to probe expansion and
de Sitter vacuum correlations
\cite{Fuentes:2010expanding,Kanno:2016desitter,Li:2026bxt}.
Group-theoretic and Bloch-vector formulations describe fermion
production geometrically \cite{Min:2018rxw,Boonpan:2026bloch}.
Quantum simulations and direct numerical treatments also follow
fermion production in expanding or curved spacetimes
\cite{Gong:2025lmj,Alkhateeb:2026heb}.
The connection between fermions and Krylov complexity is already
established in several distinct settings.
Operator complexity has been studied in interacting Majorana and
Sachdev--Ye--Kitaev (SYK) models, their deformations and double-scaled
limits, and dissipative fermionic systems
\cite{Parker:2018yvk,Rabinovici:2020edge,Chapman:2024deformed,Anegawa:2024xwv,Liu:2022open,Bhattacharjee:2022dissipative}.
State spread has been used to resolve topological transitions and
reference-state dependence in Kitaev and two-band models
\cite{Caputa:2022eye,Caputa:2022fdu,Chaudhuri:2026twoband},
and to study quenches, work statistics, and periodic driving in
free-fermion systems \cite{Gautam:2023hhk,Gill:2026driven}.
Further developments include universal scaling under slow drives
across critical points, flat-band fermionic ladders, and fermionic
quantum circuits
\cite{Grabarits:2025universal,Banerjee:2026flat,Xia:2025circuits}.
Field-theory constructions address fermionic Gaussian states,
relativistic and Lifshitz-type Dirac fields, and nonrelativistic
fermions at finite chemical potential
\cite{Adhikari:2023jui,Avdoshkin:2022xuw,Imani:2025jly,He:2024schrodinger,He:2025chemical}.
Recent non-inertial work also relates fermionic $\mathrm{SU}(2)$
pair dynamics to Krylov weights and spherical state geometry in
an Unruh setting
\cite{Liu:2026noninertial}.
These results leave open how slow-roll redshift and an axial
background jointly control coherent, helicity-resolved Majorana-pair
transfer in a fixed Krylov basis.

We consider a massive two-component Majorana field with a derivative
axial coupling to a rolling axion in a spatially flat inflationary
background \cite{Adshead:2015kza,Li:2026bxt}.
In conventional treatments, the rescaled field is decomposed into
helicity modes with time-dependent mode functions and creation and
annihilation operators fixed by the initial vacuum.
Their Bogoliubov mixing describes fermion production
\cite{Adshead:2015kza,Adshead:2018phenomenology} and the bipartite
entanglement of primordial Majorana modes \cite{Li:2026bxt}.
Complementary kinetic formulations extract particle densities from
Wigner functions \cite{Garbrecht:2002pd}.
The same $(\boldsymbol{k},-\boldsymbol{k})$ pairing structure offers
a connection to fermionic Krylov dynamics: Pauli exclusion restricts
each even-parity helicity sector to the vacuum and one-pair states,
which form a compact $\mathrm{SU}(2)$ sector
\cite{Gautam:2023hhk,Liu:2026noninertial}.
Making this connection requires specifying the canonical operators
and the initial seed
\cite{ElizagaNavascues:2019asy,Balasubramanian:2025xkj}; a Krylov weight
is therefore not automatically the particle number defined by
another vacuum or mode basis \cite{Dabrowski:2016tsx}.
During slow roll, $H$ and $\dot{\bar\phi}$ are nearly constant,
while $x=k/(aH)$ decreases continuously.
This redshift makes the helicity sectors continuously driven
two-state systems, with the fermion mass and axial coupling setting
competing scales. Krylov methods have also been developed for
time-dependent generators and driven optical Hamiltonians
\cite{Takahashi:2024hex,Chowdhury:2024qaj,FarajiAstaneh:2026aks}.

The resulting problem concerns both the amount of transfer and its
phase dependence. The Krylov weight gives the one-pair probability in the chosen basis
but does not specify the relative phase between the two amplitudes.
An instantaneous eigenfrequency likewise gives a spectral scale
without determining the evolving state.
We therefore ask how mass and axial coupling govern coherent
transfer, whether stronger coupling necessarily enhances the
helicity contrast, and whether similar spectra or nearly stationary
weights can conceal different phase evolution.
To address these questions, we construct the helicity Hamiltonian
directly from the field and its conjugate momentum, choose a fixed
two-site Krylov basis, and evolve the two complex state amplitudes.
Bloch coordinates and the probability current then allow us to
follow Krylov weights, relative coherence, and transfer together,
and to examine how their helicity dependence records the preceding
redshift evolution.

The paper is organized as follows. In Sec.~\ref{MajoPairKrylDyna},
we expand the Majorana two-mode state in each helicity sector in a
fixed two-dimensional Krylov basis and derive the evolution equations
for its two complex amplitudes from the helicity Hamiltonian.
We also present the dimensionless eigenfrequency of this Hamiltonian
and the Krylov complexity of the pair state. In
Sec.~\ref{CoheTran}, we use Bloch coordinates and the
probability current to show how the fermion mass and axial coupling
affect the complexity contrast between helicities, coherent phase
evolution, probability transfer, and late-time dynamics.
Section~\ref{ConcAndDisc} summarizes the main conclusions and
discusses their scope and future extensions.
Appendix~\ref{QuadHamiHeli} constructs the quadratic
helicity Hamiltonian through a direct canonical transformation of
the field and its conjugate momentum, and establishes two-site
Krylov closure. Appendix~\ref{ModeEomsChec} verifies consistency
with the original Majorana mode equations, while
Appendix~\ref{NumeDeta} specifies the numerical
implementation and analytic checks.

\section{Hamiltonian and finite Krylov dynamics of Majorana pairs \label{MajoPairKrylDyna}}

We consider a two-component Majorana spinor field in a spatially flat
inflationary background with scale factor $a(\tau)$, mass $m$, and
axial coupling $C_{\mathrm{A-F}}\partial_\mu\bar\phi/f$.
A prime denotes a conformal-time derivative and a dot a cosmic-time
derivative. The field theory in an axion-inflationary background is
described in Refs.~\cite{Adshead:2015kza,Li:2026bxt}. Here we start
directly from the quadratic Hamiltonian in the helicity basis and
refer to those works for the Lagrangian formulation. A linear canonical helicity transformation of the field and its
conjugate momentum defines $\hat a_{\boldsymbol{k}}^{(s)}(\tau)$ and
$\hat a_{-\boldsymbol{k}}^{(s)\dagger}(\tau)$, with $s=\pm\tfrac12$. In Appendix~\ref{QuadHamiHeli}, the transformation and the momentum-space field Hamiltonian are given, and the canonical anti-commutators are checked as well. For each momentum pair, we define
\begin{equation}
	\begin{aligned}
		\hat J_{+,\boldsymbol{k}}^{(s)}(\tau)
		&=\hat a_{-\boldsymbol{k}}^{(s)\dagger}(\tau)
		\hat a_{\boldsymbol{k}}^{(s)\dagger}(\tau),\\
		\hat J_{-,\boldsymbol{k}}^{(s)}(\tau)
		&=\hat a_{\boldsymbol{k}}^{(s)}(\tau)\hat a_{-\boldsymbol{k}}^{(s)}(\tau),\\
		\hat J_{z,\boldsymbol{k}}^{(s)}(\tau)
		&=\frac12\left(
		\hat a_{-\boldsymbol{k}}^{(s)\dagger}(\tau)\hat a_{-\boldsymbol{k}}^{(s)}(\tau)
		-\hat a_{\boldsymbol{k}}^{(s)}(\tau)\hat a_{\boldsymbol{k}}^{(s)\dagger}(\tau)
		\right).
	\end{aligned}
	\label{MajoSuTwoGene}
\end{equation}These generators satisfy the $\mathfrak{su}(2)$ algebra. In this
helicity basis, the quadratic Hamiltonian takes the form
\begin{equation}
	\begin{aligned}
		&\hat H_{\text{(Majo)}}(\tau)
		=\sum_{s=\pm\frac12}\int_{\mathbb R^{3+}}\frac{d^3k}{(2\pi)^3}
		\bigg[2ma(\tau)\hat J_{z,\boldsymbol{k}}^{(s)}(\tau)\\
		&-\left(2sk+\frac{C_{\mathrm{A-F}}\bar\phi'(\tau)}{f}\right)
		\left(\hat J_{+,\boldsymbol{k}}^{(s)}(\tau)
		+\hat J_{-,\boldsymbol{k}}^{(s)}(\tau)\right)\bigg].
	\end{aligned}
	\label{QuadraHamilTimeHelicity}
\end{equation}The domain $\mathbb R^{3+}$ contains one representative of each
$(\boldsymbol{k},-\boldsymbol{k})$ pair. The normalization and canonical
rotation are checked against the original Majorana mode equations in
Appendix~\ref{ModeEomsChec}.

Choosing the canonical vacuum at $\tau_0$ as the seed, the standard
$j=1/2$ $\mathrm{SU}(2)$ Krylov construction
\cite{Balasubramanian:2022tpr,Gautam:2023hhk} gives the time-independent
basis
\begin{equation}
	\begin{aligned}
		|K_{0}^{(s)}\rangle_{\boldsymbol{k},-\boldsymbol{k}}&=|0_{\boldsymbol{k}}^{(s)},0_{-\boldsymbol{k}}^{(s)}\rangle_{\tau_0},
		\\
		|K_{1}^{(s)}\rangle_{\boldsymbol{k},-\boldsymbol{k}}&=\eta_{s}\hat{J}_{+,\boldsymbol{k}}^{(s)}(\tau_{0})|K_{0}^{(s)}\rangle_{\boldsymbol{k},-\boldsymbol{k}},\\
		\eta_s&=-\operatorname{sgn}(2sx_0-\vartheta).
	\end{aligned}
	\label{MajoFixKrylovBasis}
\end{equation}The dimensionless quantities entering the phase convention are
\begin{align}
	&x=\frac{k}{aH}~,~\vartheta\!=-\frac{C_{\text{A-F}}}{f}\frac{\dot{\bar{\phi}}}{H}\!=\!\frac{\sqrt{2\epsilon}C_{\text{A-F}}M_{\text{pl}}}{f}.
\end{align}Here $H=\dot a/a$, $\epsilon=-\dot H/H^2$, and $M_{\text{pl}}$ is
the reduced Planck mass; the last equality uses the slow-roll relation
$\dot{\bar\phi}=-\sqrt{2\epsilon}HM_{\text{pl}}$.
We write $x_0=k/[a(\tau_0)H]$ and work at leading slow-roll order,
where $H$ and $\dot{\bar\phi}$ are approximately constant and hence
$\vartheta$ is constant. The phase $\eta_s$ makes the initial hopping
positive. For a fixed momentum and helicity sector, we use
$|K_0\rangle$ and $|K_1\rangle$ as shorthand for the basis states in
Eq.~\eqref{MajoFixKrylovBasis}. The Pauli principle terminates the
chain after $|K_1\rangle$, and the Hamiltonian preserves this
even-parity sector throughout the evolution. We keep the basis fixed
when the hopping changes sign; its closure is discussed in
Appendix~\ref{CanoRelaAndTwoSiteClos}.

The two-mode Majorana state discussed in Ref.~\cite{Li:2026bxt}
can therefore be expanded in this basis as
\begin{align}
	\label{TwoModeQuanStateDecom}
	&|\Psi_{\boldsymbol{k}}^{(s)}(\tau)\rangle
	=\psi_{0,k}^{(s)}(\tau)|K_0\rangle+\psi_{1,k}^{(s)}(\tau)|K_1\rangle
\end{align}The time dependence is carried by the complex
amplitudes $\psi_{0,k}^{(s)}$ and $\psi_{1,k}^{(s)}$, which obey the
Schr\"odinger equation
$\text{i}\partial_\tau|\Psi\rangle=\hat H_S(\tau)|\Psi\rangle$.
To apply this equation in the fixed basis, we distinguish the
Schr\"odinger-picture Hamiltonian $\hat H_S(\tau)$ from the
field-defined Heisenberg-picture operator in
Eq.~\eqref{QuadraHamilTimeHelicity}. They are related by the
time-evolution operator $\hat{\mathcal U}(\tau,\tau_0)$:
\begin{align}
	\label{HamilInSchro}
	\hat{H}_{(\mathrm{Majo})}(\tau)&=\hat{\mathcal{U}}^{\dagger}(\tau,\tau_{0})\hat{H}_{S}(\tau)\hat{\mathcal{U}}(\tau,\tau_{0})\\
	\nonumber
	\hat{a}_{\boldsymbol{k}}^{(s)}(\tau)&=\hat{\mathcal{U}}^{\dagger}(\tau,\tau_{0})\hat{a}_{\boldsymbol{k}}^{(s)}(\tau_{0})\hat{\mathcal{U}}(\tau,\tau_{0})
\end{align}Here $\text{i}\partial_\tau\hat{\mathcal U}=\hat H_S\hat{\mathcal U}$ and
$\hat{\mathcal U}(\tau_0,\tau_0)=\hat{\boldsymbol 1}$.
These relations imply that $\hat H_S(\tau)$ has the same quadratic
form as Eq.~\eqref{QuadraHamilTimeHelicity}, with the generators
expressed through the fixed operators
$\hat a_{\pm\boldsymbol{k}}^{(s)}(\tau_0)$ and the background
coefficients evaluated at $\tau$. Constructing $\hat H_S$ this way
requires no prior solution for $\hat{\mathcal U}$.
Within each pairing sector, the Krylov basis is time independent.
Projecting the
Schr\"odinger equation onto $|K_0\rangle$ and $|K_1\rangle$ gives
\begin{align}
	\label{ComplexAmpliODE}
	&\text{i}\partial_{\tau}\left(\begin{array}{c}
		\psi_{0,k}^{(s)}\\
		\psi_{1,k}^{(s)}
	\end{array}\right)=\tilde{\boldsymbol{H}}_{k}^{(s)}\cdot\left(\begin{array}{c}
		\psi_{0,k}^{(s)}\\
		\psi_{1,k}^{(s)}
	\end{array}\right),\\
	\nonumber
	&\tilde{\boldsymbol{H}}_{k}^{(s)}\!=\!\left(\begin{array}{cc}
		-ma & \eta_{s}\big(aH\vartheta\!-\!2sk\big)\\
		\eta_{s}\big(aH\vartheta\!-\!2sk\big) & ma
	\end{array}\right).
\end{align}

We choose the initial two-mode state to be the canonical vacuum at
$\tau_0$, so the amplitude initial conditions are
\begin{align}
	\begin{pmatrix}\psi_{0,k}^{(s)}(\tau_0)\\\psi_{1,k}^{(s)}(\tau_0)\end{pmatrix}
	&=\begin{pmatrix}1\\0\end{pmatrix}.
\end{align}

At leading slow-roll order, $a(\tau)=-1/(H\tau)$. For numerical
evolution, we introduce the e-fold time $N$ and express the redshifting
momentum as
\begin{equation}
	\begin{aligned}
		N&=\ln\frac{a(\tau)}{a(\tau_0)},\\
		x&=\frac{k}{aH}=x_0e^{-N}
	\end{aligned}
	\label{MajoDimePara}
\end{equation}
The initial slice is thus $N=0$ for every momentum and helicity.
The amplitudes may equivalently be regarded as functions of $N$,
using $d/d\tau=aH\,d/dN$. Dividing the projected Hamiltonian in Eq.~\eqref{ComplexAmpliODE}
by $aH$ gives the dimensionless evolution problem
\begin{equation}
	\begin{aligned}
		\text{i}\frac{d}{dN}
		\begin{pmatrix}\psi_{0,k}^{(s)}\\\psi_{1,k}^{(s)}\end{pmatrix}
		&=\frac{\tilde{\boldsymbol H}_k^{(s)}}{aH}
		\begin{pmatrix}\psi_{0,k}^{(s)}\\\psi_{1,k}^{(s)}\end{pmatrix}.\end{aligned}
	\label{MajoKrylStatEvol}
\end{equation}

For later use, we write the common off-diagonal entry of
$\tilde{\boldsymbol H}_k^{(s)}/(aH)$ as
\begin{align}
		\label{Definegks}
		&g_k^{(s)}=\eta_s(\vartheta-2sx).
	\end{align}

The mass fixes the diagonal entries, while the axial coupling and
redshifting momentum determine the signed hopping $g_k^{(s)}$.
Together with the initial amplitudes $(1,0)$ at $N=0$, this equation
specifies the numerical problem used below.

The projected Hamiltonian is Hermitian, so the evolution preserves
$|\psi_{0,k}^{(s)}|^2+|\psi_{1,k}^{(s)}|^2=1$.
In the orthonormal Krylov basis, $|\psi_{n,k}^{(s)}|^2$ is the
probability of occupying site $n$. The pair Krylov complexity is
the mean site index. Since only the vacuum and one-pair sites are
accessible, it reduces to
\begin{equation}
	\begin{aligned}
		\mathcal K_{\boldsymbol{k}}^{(s)}
		&=\sum_{n=0}^{1}n\,|\psi_{n,k}^{(s)}|^2=|\psi_{1,k}^{(s)}|^2~,~
		0\leq\mathcal K_{\boldsymbol{k}}^{(s)}\leq1.
	\end{aligned}
	\label{MajoCompAndFreq}
\end{equation}
Thus $\mathcal K_{\boldsymbol{k}}^{(s)}$ directly measures transfer
from the vacuum site to the one-pair site.

The spectral scale follows from the same projected Hamiltonian.
Its conformal-time eigenvalues are $\pm\omega_k^{(s)}$; diagonalizing
Eq.~\eqref{ComplexAmpliODE} and using $\eta_s^2=1$ gives the positive
dimensionless eigenfrequency
\begin{equation}
	\begin{aligned}
		\Omega_k^{(s)}&\equiv\frac{\omega_k^{(s)}}{aH}=\sqrt{\left(\frac mH\right)^2+(2sx-\vartheta)^2}.
	\end{aligned}
	\label{MajoPairEige}
\end{equation}
The dimensionless level separation is $2\Omega_k^{(s)}$.
The transfer also depends on the state orientation relative to the
Hamiltonian, encoded in the two complex amplitudes. In particular,
their relative phase enters $\psi_{0,k}^{(s)*}\psi_{1,k}^{(s)}$ and
determines the probability flow together with the hopping. This
motivates the coherence and phase-space observables introduced in
the next section. All results refer to the same canonical initial
preparation and fixed pair basis.

\section{Coherent transfer and helicity asymmetry in Krylov space \label{CoheTran}}

It is easy to see that the Krylov complexity depends only on the
modulus of $\psi_{1,k}^{(s)}$ and gives the probability of occupying
the second Krylov site. However, it does not capture the relative
phase between $\psi_{0,k}^{(s)}$ and $\psi_{1,k}^{(s)}$.
To resolve this phase information in the Krylov basis as well,
we define the following phase-space coordinates:
\begin{equation}
	\begin{aligned}
		\label{MajoKryPhaseSpace}
		&\boldsymbol R_{\mathrm K,k}^{(s)}
		=\left(X_{\mathrm K,k}^{(s)},Y_{\mathrm K,k}^{(s)},Z_{\mathrm K,k}^{(s)}\right)\\
		&=\big(2\operatorname{Re}[\psi_{0,k}^{(s)*}\psi_{1,k}^{(s)}],2\operatorname{Im}[\psi_{0,k}^{(s)*}\psi_{1,k}^{(s)}],
		1-2\mathcal K_{\boldsymbol{k}}^{(s)}\big).
	\end{aligned}
\end{equation}
This is the standard Bloch-vector representation of a normalized
two-state system \cite{Feynman:1957geometry}, applied here to the fixed
$j=1/2$ Krylov sector
\cite{Balasubramanian:2022tpr,Gautam:2023hhk}.
Normalization gives $|\boldsymbol R_{\mathrm K,k}^{(s)}|=1$.
The resulting sphere represents the pure-state phase space of the
two-site Krylov sector: its poles are the vacuum and one-pair states.
The coherence magnitude obeys
$[X_{\mathrm K,k}^{(s)}]^2+[Y_{\mathrm K,k}^{(s)}]^2
=4\mathcal K_{\boldsymbol{k}}^{(s)}(1-\mathcal K_{\boldsymbol{k}}^{(s)})$;
the additional information beyond the complexity is its direction.
In components, Eq.~\eqref{MajoKrylStatEvol} gives
\begin{equation}
	\frac{d}{dN}
	\begin{pmatrix}
		X_{\mathrm K,k}^{(s)}\\
		Y_{\mathrm K,k}^{(s)}\\
		Z_{\mathrm K,k}^{(s)}
	\end{pmatrix}
	=2\begin{pmatrix}
		0&\tfrac{m}{H}&0\\
		-\tfrac{m}{H}&0&-g_k^{(s)}\\
		0&g_k^{(s)}&0
	\end{pmatrix}
	\begin{pmatrix}
		X_{\mathrm K,k}^{(s)}\\
		Y_{\mathrm K,k}^{(s)}\\
		Z_{\mathrm K,k}^{(s)}
	\end{pmatrix}.
	\label{MajoKrylPrecCurr}
\end{equation}
The matrix implements the ordinary three-dimensional cross product
with $2(g_k^{(s)},0,-m/H)$ in the $(X_{\mathrm K},Y_{\mathrm K},Z_{\mathrm K})$
coordinates. It generates norm-preserving precession in the Krylov
Bloch space \cite{Feynman:1957geometry}, with instantaneous angular
speed $2\Omega_k^{(s)}$.

Probability exchange between the two sites follows the discrete
continuity relation, as for bond currents in lattice quantum
mechanics \cite{Gaury:2014time}. The amplitude equations imply
\begin{align}
	\label{MajoKrylovProbaCur}
	\mathcal I_{\mathrm K,k}^{(s)}
	&\equiv\frac{d\mathcal K_{\boldsymbol{k}}^{(s)}}{dN}=\frac{d|\psi_{1,k}^{(s)}|^2}{dN}
	=-\frac{d|\psi_{0,k}^{(s)}|^2}{dN}\\
	\nonumber
	&=-2g_k^{(s)}\operatorname{Im}
	\big[\psi_{0,k}^{(s)*}\psi_{1,k}^{(s)}\big]=-g_k^{(s)}Y_{\mathrm K,k}^{(s)}.
\end{align}Thus $\mathcal I_{\mathrm K,k}^{(s)}$ is the net probability current
from the vacuum site $|K_0\rangle$ to the one-pair site $|K_1\rangle$
per e-fold. A positive current increases the one-pair probability and
the complexity while decreasing the vacuum probability; a negative
current reverses this transfer. Its direction depends on the product
of the signed hopping and the imaginary coherence, so the sign of
$g_k^{(s)}$ alone does not determine the flow. A vanishing current
means no instantaneous probability exchange, but the coherence phase
can still evolve. The mass influences the current through the
evolution of $Y_{\mathrm K,k}^{(s)}$.

The same $j=1/2$ $\mathrm{SU}(2)$ algebra underlies the momentum
pairing blocks of quadratic fermion chains studied under quenches
and periodic driving \cite{Gautam:2023hhk}. At the level of each
block, both systems admit two-state dynamics, with a spectral
rotation scale and a transfer amplitude that also depends on the
state orientation. Related Bloch descriptions have been developed
for fermion creation in curved spacetime \cite{Boonpan:2026bloch}.
Here the drive follows the continuous cosmological redshift
$x=x_0e^{-N}$, and the axial coupling makes it helicity dependent.
The weights here describe transfer between the canonical vacuum and
one-pair states in a fixed Krylov basis, using the same initial
preparation for both helicities.

\subsection{Spectral scales and dynamical helicity asymmetry \label{CoupResp}}

\begin{figure}[h]
	\centering
	\includegraphics[width=\linewidth]{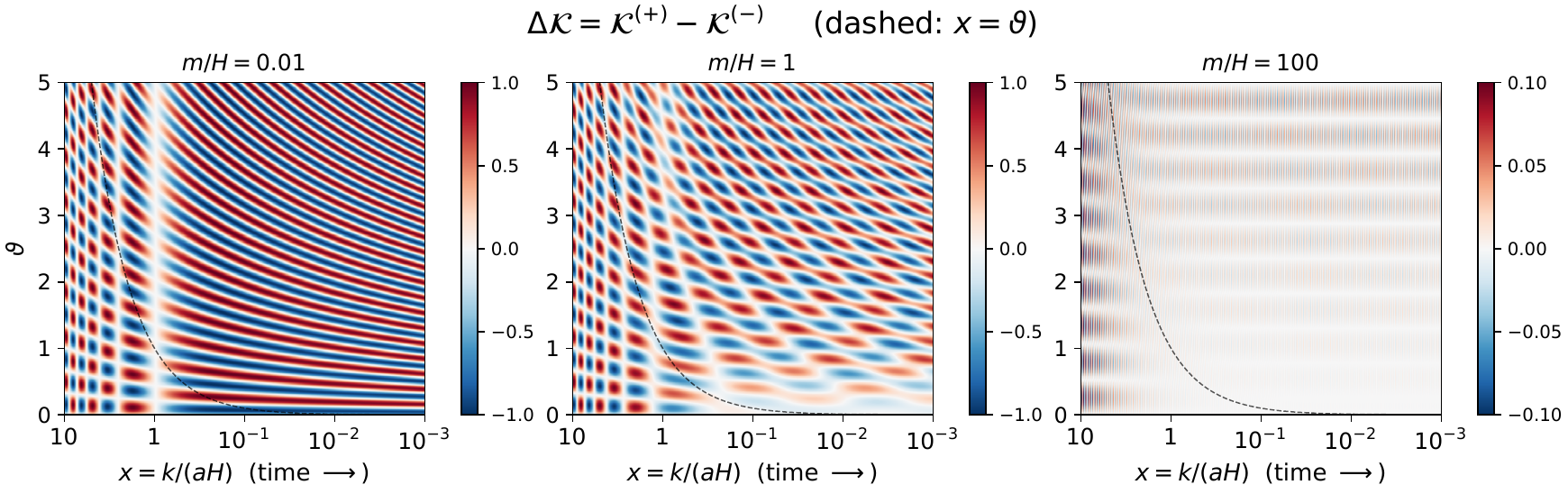}
	\caption{Helicity contrast of Krylov complexity. From left to right,
		the panels show $\Delta\mathcal K=\mathcal K^{(+)}-\mathcal K^{(-)}$ over $10\geq x=k/(aH)\geq10^{-3}$ and $0\leq\vartheta\leq5$ for $m/H=0.01,1,100$. The superscripts $(\pm)$ denote
		$s=\pm1/2$. The horizontal axis is logarithmic; time increases
		from left to right as $x$ decreases. All trajectories start from
		the same canonical vacuum at $x_0=1000$.
		Red and blue indicate larger one-pair Krylov weights in the positive and negative helicity sectors, respectively. The color ranges are $[-1,1]$ in the first two panels and $[-0.1,0.1]$ in the last. Black dashed curves mark $x=\vartheta$, where the positive-helicity hopping vanishes.}
	\label{fig:majorana_coupling_response}
\end{figure}

We solve Eq.~\eqref{MajoKrylStatEvol} for
$m/H=0.01,1,100$ and continuously scan $0\leq\vartheta\leq5$ by
varying $C_{\mathrm{A-F}}$ at fixed $f$ and fixed background.
All runs use the same canonical vacuum at $x_0=1000$ and evolve to
$x_{\rm end}=10^{-3}$; the basis phase $\eta_s$ is fixed for each
helicity throughout the scan. Figure~\ref{fig:majorana_coupling_response}
maps $\Delta\mathcal K=\mathcal K^{(+)}-\mathcal K^{(-)}$ over
$10\geq x\geq10^{-3}$, with $(\pm)$ denoting $s=\pm1/2$.
Each horizontal cut follows one fixed momentum mode as the universe
expands. The dimensional parameters are given in Appendix~\ref{NumeDeta}.

Figure~\ref{fig:majorana_coupling_response} shows that a heavy Majorana
mass suppresses the helicity asymmetry of the Krylov complexity:
$|\Delta\mathcal K|$ can approach unity for the light and intermediate
masses, but remains below about $0.10$ for $m/H=100$.
This is consistent with the dimensionless eigenfrequencies, since
$s=\pm1/2$ gives
\begin{equation}
	\begin{aligned}
		\big[\Omega_k^{(s)}\big]^2
		&=\left(\frac mH\right)^2+x^2+\vartheta^2-4s\vartheta x,\\
		\Omega_k^{(+1/2)}-\Omega_k^{(-1/2)}
		&=-\frac{4\vartheta x}
		{\Omega_k^{(+1/2)}+\Omega_k^{(-1/2)}}.
	\end{aligned}
	\label{MajoHeliSpecSpli}
\end{equation}
Increasing $m/H$ at fixed $x$ and $\vartheta$ suppresses the frequency
splitting; it also aligns the precession axis with $Z_{\mathrm K}$,
reducing late-time probability transfer. A smaller mass allows the
helicity-dependent term to become more prominent. At $\vartheta=0$,
the momentum contribution depends only on $s^2=1/4$; the two helicities
then evolve identically for the common preparation, giving
$\Delta\mathcal K=0$. For $\vartheta\gg x,m/H$, the common
$\vartheta^2$ term instead reduces the fractional frequency splitting,
but this does not ensure a small accumulated $\Delta\mathcal K$.
Increasing $\vartheta$ through $C_{\mathrm{A-F}}$ also strengthens the
cubic coupling of an inflaton fluctuation to a fermion pair.
Extending the scan therefore requires control of interaction
corrections and negligible backreaction on the prescribed slow-roll
background \cite{Adshead:2018phenomenology}; the validity bound is
model dependent. Thus $\Omega_k^{(s)}$ characterizes the instantaneous
spectrum, whereas $\Delta\mathcal K$ also depends on the coherent
evolution of the prepared state.

The band structure contains information that the instantaneous
eigenfrequencies alone do not determine. In the $m=0$ limit,
the matrix Hamiltonians in
Eq.~\eqref{MajoKrylStatEvol} commute at different
times. Integrating the signed hopping with initial amplitudes $(1,0)$
gives\begin{equation}
	\begin{aligned}
		\left.\Delta\mathcal K\right|_{m=0}
		={}-\sin\!\left[2(x_0-x)\right]\times\sin\!\left[2\vartheta\ln\frac{x_0}{x}\right].
	\end{aligned}
	\label{MajoMassHeliCont}
\end{equation}
The redshift and accumulated axial phases generate the alternating
red and blue bands, so stronger coupling need not increase the
contrast at a fixed observation time. In particular, the first factor
vanishes at $2(x_0-x)=n\pi$, with integer $n$.
For $x_0=1000$, the node $x=1000-318\pi\simeq0.973536$ accounts
for the nearly white band close to $x=1$ in the $m/H=0.01$ panel.
Its location depends on the initial preparation: a small mass does
not universally place such a band at horizon exit. A finite mass
deforms these phase-cancellation bands. The dashed curve $x=\vartheta$
has a different origin: only the positive-helicity hopping vanishes
there, giving zero instantaneous positive-helicity current and the
minimum dimensionless gap $2m/H$. It does not require equal helicity
weights, which retain their preceding evolution.

Figure~\ref{fig:majorana_coupling_response} compares Krylov-site
probabilities but does not resolve their relative phases; equal
helicity weights can still carry different coherences. We therefore
turn to phase-space trajectories. Their $Z_{\mathrm K}$ coordinate
encodes the complexity, the transverse coordinates resolve the
coherence phase, and
Eq.~\eqref{MajoKrylovProbaCur} relates this
coherence to the instantaneous probability-transfer response.

\subsection{Coherent trajectories and helicity-dependent transfer}
\label{CoheOrbi}

\begin{figure}[h]
	\centering
	\includegraphics[width=0.88\linewidth]{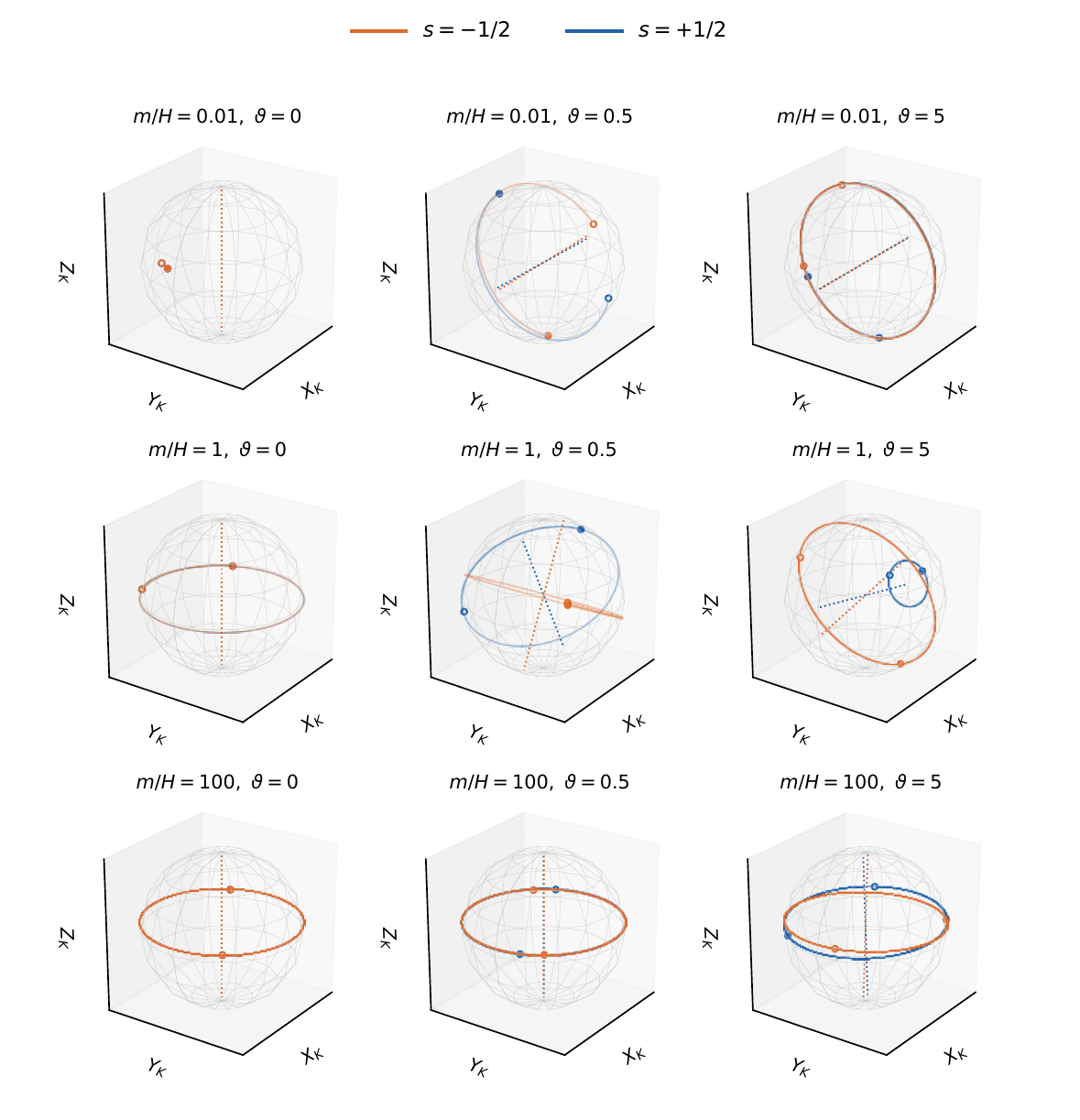}
	\caption{Coherent trajectories on the unit Krylov sphere.
		The axes show $X_{\mathrm K,k}^{(s)}$, $Y_{\mathrm K,k}^{(s)}$,
		and $Z_{\mathrm K,k}^{(s)}=1-2\mathcal K_{\boldsymbol{k}}^{(s)}$.
		Rows from top to bottom use $m/H=0.01,1,100$; columns from left
		to right use $\vartheta=0,0.5,5$.
		Blue and orange denote $s=+1/2$ and $s=-1/2$, respectively.
		The displayed trajectories follow decreasing $x$ from $0.05$ to
		$10^{-3}$. They are segments of the evolution from the common
		canonical vacuum at $x_0=1000$.
		Open and filled markers indicate the start and end of the displayed
		window. Dotted lines show the limiting precession axes.
		All panels use the same unit-radius sphere.}
	\label{fig:majorana_krylov_orbits}
\end{figure}

\begin{figure}[h]
	\centering
	\includegraphics[width=\linewidth]{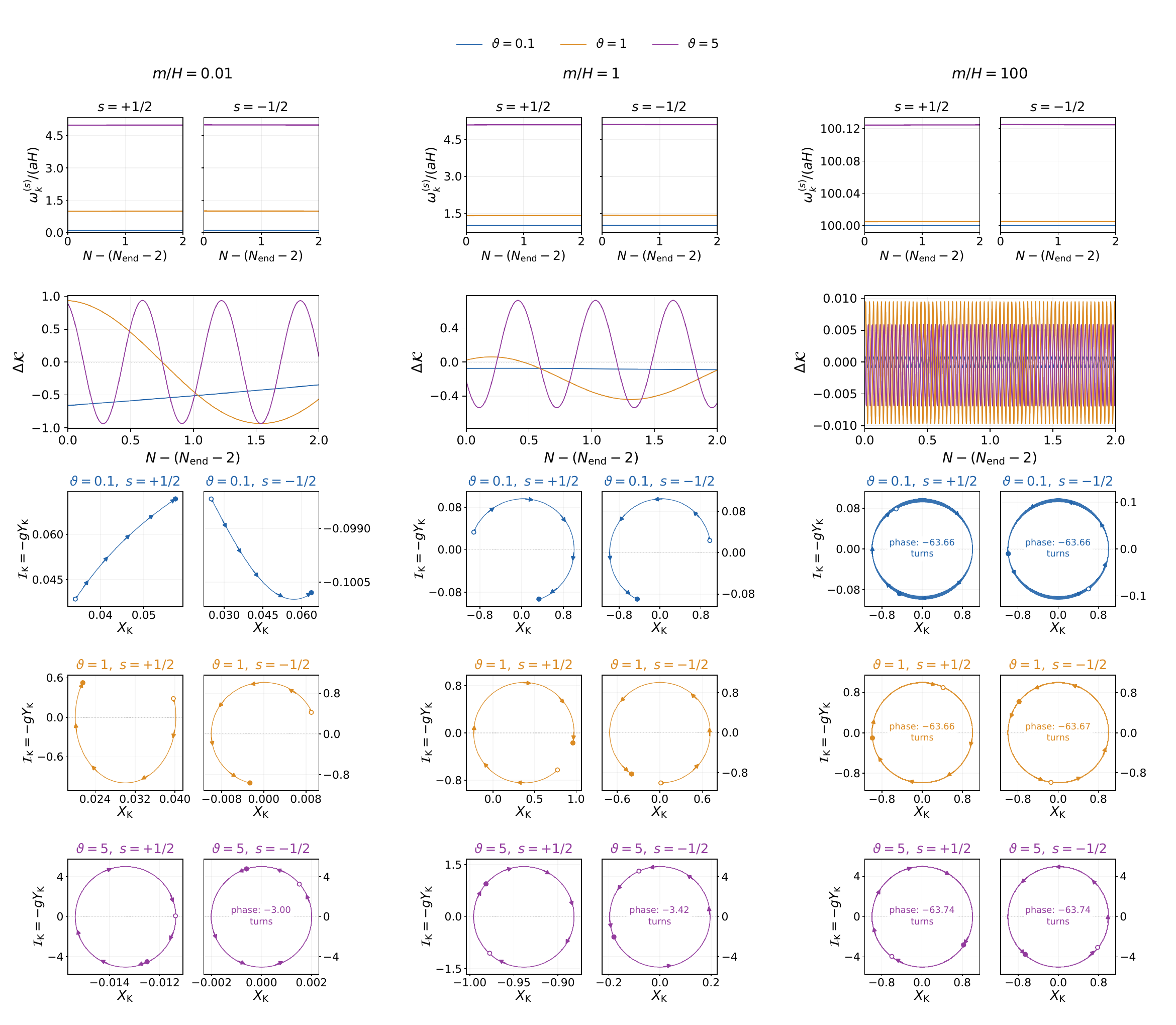}
	\caption{Enlarged views of probability transfer, complementing the
		Krylov-sphere trajectories in Fig.~\ref{fig:majorana_krylov_orbits}.
		Columns from left to right use $m/H=0.01,1,100$.
		Blue, orange, and purple identify $\vartheta=0.1,1,5$ throughout.
		The first row plots the positive dimensionless eigenfrequency
		$\Omega_k^{(s)}=\omega_k^{(s)}/(aH)$ against
		$N-(N_{\rm end}-2)$, with three coupling curves in each helicity panel.
		The second row plots the helicity contrast $\Delta\mathcal K$
		against the same time coordinate for the same three couplings.
		Rows three to five use $\vartheta=0.1,1,5$, respectively, and plot
		$X_{\mathrm K,k}^{(s)}$ horizontally and
		$\mathcal I_{\mathrm K,k}^{(s)}=-g_k^{(s)}Y_{\mathrm K,k}^{(s)}$
		vertically. In every pair of small panels, $s=+1/2$ is on the left
		and $s=-1/2$ is on the right.
		All panels cover $N_{\rm end}-2\leq N\leq N_{\rm end}$, with
		$N_{\rm end}=\ln(10^6)$ and $x_{\rm end}=10^{-3}$.
		The state is evolved from the canonical
		vacuum at $x_0=1000$ and is not reset at the start of this window.
		The current measures the change in Krylov weight per e-fold.
		Positive and negative currents indicate transfer toward the one-pair
		and vacuum sites, respectively. Each trajectory panel uses its own
		axis limits. Arrows indicate increasing $N$; open and filled markers
		denote the start and end of the window. Repeated cycles can overlap.
		Phase labels give the signed net unwrapped change of
		$\arg(X_{\mathrm K}+\text{i}Y_{\mathrm K})/(2\pi)$ when its magnitude
		is at least one turn. They count the original coherence phase,
		not turns in the current projection.}
	\label{fig:majorana_late_coherence}
\end{figure}

Figure~\ref{fig:majorana_krylov_orbits} gives a global view of the
mass dependence: changing the ratio of mass to axial coupling tilts
the precession axis and changes the range swept along
$Z_{\mathrm K}=1-2\mathcal K$. Light pairs can explore a large
occupation range, whereas the heavy-mass orbits rotate close to a
fixed latitude. Figure~\ref{fig:majorana_late_coherence} complements
this three-dimensional picture by enlarging the late trajectories
and replacing $Y_{\mathrm K,k}^{(s)}$ by the probability current
$\mathcal I_{\mathrm K,k}^{(s)}=-g_k^{(s)}Y_{\mathrm K,k}^{(s)}$.
The resulting $(X_{\mathrm K},\mathcal I_{\mathrm K})$ projection
compares the real coherence directly with the direction and rate of
occupation transfer. It is a time-dependent rescaling of the Bloch
projection, rather than another unit-disk representation.
The frequency panels provide the spectral scale for each trajectory;
the $\Delta\mathcal K$ panels give a compact occupation comparison.
The sphere plots use $\vartheta=0,0.5,5$, while the enlarged plots
use $\vartheta=0.1,1,5$ and a common two-e-fold window.

The relation between these views follows from
Eq.~\eqref{MajoKrylPrecCurr}. Wherever
$g_k^{(s)}\ne0$, it implies
\begin{equation}
	\begin{aligned}
		\frac{dX_{\mathrm K,k}^{(s)}}{dN}
		&=-\frac{2m/H}{g_k^{(s)}}\mathcal I_{\mathrm K,k}^{(s)},\\
		\frac{d\mathcal I_{\mathrm K,k}^{(s)}}{dN}
		&=\frac{1}{g_k^{(s)}}\frac{dg_k^{(s)}}{dN}
		\mathcal I_{\mathrm K,k}^{(s)}\\
		&\quad+2g_k^{(s)}\left(\frac mH X_{\mathrm K,k}^{(s)}
		+g_k^{(s)}Z_{\mathrm K,k}^{(s)}\right).
	\end{aligned}
	\label{MajoCurrPlanEvol}
\end{equation}
As $x\to0$, the momentum term $2sx$ decays. For nonzero
$\vartheta$, $g_k^{(s)}\to\eta_s\vartheta$ and
$(dg_k^{(s)}/dN)/g_k^{(s)}\to0$, leaving constant mass and axial
terms. We write the limiting frequency, axis, and state projection as
\begin{equation}
	\begin{aligned}
		\Omega_\infty&=\sqrt{\left(\frac mH\right)^2+\vartheta^2},\\
		\boldsymbol n_\infty^{(s)}
		&=\frac{(\eta_s\vartheta,0,-m/H)}{\Omega_\infty},\\
		D_\parallel^{(s)}
		&=\boldsymbol R_{\mathrm K,k}^{(s)}\cdot\boldsymbol n_\infty^{(s)}.
	\end{aligned}
	\label{MajoLateAxis}
\end{equation}
The projection $D_\parallel^{(s)}$ is conserved in this limit. It
fixes a plane whose intersection with the unit sphere is a circle.
For nonzero mass and coupling, the constant rescaling
$\mathcal I_{\mathrm K,k}^{(s)}=-\eta_s\vartheta Y_{\mathrm K,k}^{(s)}$
projects this circle onto a closed ellipse, unless the state lies
on the axis and the orbit is a point. The current obeys
\begin{equation}
	\frac{d^2\mathcal I_{\mathrm K,k}^{(s)}}{dN^2}
	\simeq-4\Omega_\infty^2\mathcal I_{\mathrm K,k}^{(s)}.
	\label{MajoConsAxisCurr}
\end{equation}
Its frequency is fixed by the limiting Hamiltonian, while the
complexity half-amplitude also depends on the state projection:
\begin{equation}
	\begin{aligned}
		A_{\mathrm K,k}^{(s)}
		&=\frac{|\vartheta|}{2\Omega_\infty}
		\sqrt{1-[D_\parallel^{(s)}]^2}\leq\frac{|\vartheta|}{2\Omega_\infty}.
	\end{aligned}
	\label{MajoLateCompAmpl}
\end{equation}
This is the half-range over a complete cycle, not the range sampled
in a shorter window. The full oscillation and mean weight are given
in Appendix~\ref{LateRota}. At zero coupling and nonzero
mass, the complexity is constant in the limit, although transverse
coherence can still rotate at frequency $2m/H$.
At finite $x$, helicity enters
$[g_k^{(s)}]^2=(\vartheta-2sx)^2$ through $-4s\vartheta x$,
and also enters the drift term $(dg_k^{(s)}/dN)/g_k^{(s)}$.
Their helicity asymmetry vanishes at zero coupling. During the
preceding sweep at $\vartheta>0$, only the positive-helicity hopping
crosses zero at $x=\vartheta$.
The two states can therefore reach different axis projections even
when their late frequencies coincide. The term
$2(m/H)g_k^{(s)}X_{\mathrm K,k}^{(s)}$ retains this dependence on
the state orientation. As $(m/H)/|\vartheta|$ increases, the axis
tilts from the $X_{\mathrm K}$ toward the $Z_{\mathrm K}$ direction:
small mass suppresses horizontal motion, while large mass drives
rapid transverse rotation with small occupation excursions.
The sign of $g_k^{(s)}$ also reflects the negative-helicity current
plot, so opposite arrows need not mean opposite coherence-phase
rotation.

For $m/H=0.01$, increasing $\vartheta$ from $0.1$ to $5$ changes
short trajectory segments into several nearly closed loops.
Here $m/H\ll|\vartheta|$ and $x\ll|\vartheta|$. The term
$2[g_k^{(s)}]^2Z_{\mathrm K,k}^{(s)}$ dominates the current equation,
and $dZ_{\mathrm K,k}^{(s)}/dN=-2\mathcal I_{\mathrm K,k}^{(s)}$
closes the leading oscillation at frequency $2|\vartheta|$.
Equation~\eqref{MajoLateCompAmpl} allows a
half-amplitude up to $1/2$ in this regime, but the actual value still
depends on $D_\parallel^{(s)}$. Meanwhile, the factor $m/H$ in $dX_{\mathrm K,k}^{(s)}/dN$
keeps the physical horizontal range narrow. A small nonzero mass
gives this range a finite width; at exactly zero mass the ellipse
collapses to a retraced line segment. Increasing $\vartheta$ shortens
the period, so the same two-e-fold window covers a larger fraction
of the orbit. The integrated spectral scale
$\int\Omega_k^{(s)}\,dN/\pi$ gives about $0.06$, $0.64$, and
$3.18$ cycles for $\vartheta=0.1,1,5$.
At $\vartheta=0.1$, the positive-helicity current stays positive
and the negative-helicity current stays negative throughout the
window. At $\vartheta=1$, both currents change sign; at
$\vartheta=5$, they reverse repeatedly and reach magnitudes near
$5$. The nearly equal frequencies still allow different orbit
offsets: the positive-helicity trajectory is centered near
$X_{\mathrm K}=-0.0134$, while the negative-helicity trajectory
lies near $X_{\mathrm K}=0$.

At $m/H=1$ and $\vartheta=5$, both frequencies are near
$\sqrt{26}\simeq5.099$, but the positive- and negative-helicity
current peaks are about $1.45$ and $5.00$.
Their different $D_\parallel^{(s)}$ retain the earlier evolution
and set the orbit offsets and widths. Over a complete fixed-axis
cycle, the current peak is $2\Omega_\infty A_{\mathrm K,k}^{(s)}$,
so the unequal currents and occupation amplitudes express the same
helicity memory.
The positive-helicity coherence phase is bounded, while the
negative-helicity phase winds through more than three turns.
These panels show the transition from the narrow horizontal motion
of light pairs to the broader transverse motion at large mass.

For $m/H=100$, the mass term dominates over $|g_k^{(s)}|$.
The coupling between $X_{\mathrm K,k}^{(s)}$ and
$\mathcal I_{\mathrm K,k}^{(s)}$ is then controlled by the
$m/H$ terms in Eq.~\eqref{MajoCurrPlanEvol},
and Eq.~\eqref{MajoConsAxisCurr} gives frequency
$2m/H$ to leading order. Thus the eigenfrequencies remain close
to $100$, and about $64$ oscillations overlap in each trajectory
plot. The current still contains the factor $g_k^{(s)}$:
increasing $\vartheta$ raises its scale through approximately
$0.1$, $1$, and $5$, even though the frequencies change little.
At weak coupling, the current envelopes retain a small helicity
difference. The residual $2sx$ term changes $g_k^{(s)}$ between
cycles and gives the overlaid loops a finite thickness.
The individual complexity ranges are only about $10^{-3}$ at
$\vartheta=0.1$ and $0.05$ at $\vartheta=5$.
Equation~\eqref{MajoLateCompAmpl} bounds the
occupation half-amplitude by approximately $|\vartheta|/(2m/H)$.
The mass-dominated rotation keeps $Z_{\mathrm K}$ nearly fixed,
while the signed integral of the rapidly reversing current produces
these small occupation excursions. A sinusoidal current of fixed
amplitude gives an occupation amplitude smaller by the factor
$2m/H$. The small complexity variation therefore coexists with
continuing coherent probability exchange, which the enlarged plots
resolve more clearly than the sphere.

\section{Conclusion and Discussion \label{ConcAndDisc}}

In this work, we have obtained the Majorana Hamiltonian in
Eq.~\eqref{QuadraHamilTimeHelicity} directly from helicity projections of the field and its conjugate momentum, without constructing a mode
expansion or solving the mode functions. Its expression in
time-dependent creation and annihilation operators preserves the
canonical anticommutators and reproduces the original mode equations. Fermion parity and the Pauli principle close each seeded momentum--helicity sector on the vacuum and one-pair states. The fermionic two-mode state can therefore be expanded in a two-dimensional, time-independent Krylov basis with two time-dependent complex amplitudes. The time evolution of the two-mode state is encoded in these amplitudes, whose equations
follow from the time-dependent Schr\"odinger equation with the
Schr\"odinger-picture form of the quadratic helicity Hamiltonian.
Once obtained, these amplitudes determine the Krylov-space quantities of interest, including the Krylov weight, coherence, probability current, and phase-space trajectory.

Slow roll makes $H$ and $\dot{\bar\phi}$ approximately constant,
but the redshift $x=x_0e^{-N}$ continuously sweeps the Majorana-pair
Hamiltonian. The normalized pair state therefore evolves as a
two-state system driven by redshift, with a time-dependent
eigenfrequency $\Omega_k^{(s)}$. The fixed Krylov basis and Bloch
coordinates visualize its Krylov weights, relative coherence, and
probability flow along a single phase-space trajectory. The ratios
$m/H$ and $\vartheta$ control the balance between the mass term and
hopping, while $x$ sweeps the Hamiltonian orientation. For
$m/H\gg|\vartheta|$, late occupation excursions are suppressed;
a nonzero axial coupling makes the sweep helicity dependent.
The Pauli principle bounds the transfer. At late times, the Hamiltonian
fixes the precession frequency, but the state orientation also sets the
transfer amplitude. As $x\to0$, both helicities approach the same
eigenfrequency $\Omega_\infty=\sqrt{(m/H)^2+\vartheta^2}$.
Their evolved projections $D_\parallel^{(s)}$ and coherence phases
can nevertheless differ, leaving distinct orbit offsets and
transfer amplitudes. The late spectrum therefore does not erase
the helicity-dependent information accumulated during redshift.

At nonzero axial coupling, the two helicities develop different Krylov
complexities during redshift, with the contrast controlled jointly by
$m/H$, $\vartheta$, and $x=k/(aH)$, as shown by
Fig.~\ref{fig:majorana_coupling_response}.
A heavy Majorana mass suppresses this contrast within the scanned
parameter range. For light fields, the accumulated redshift and axial
phases generate the alternating bands, so the helicity contrast need
not grow monotonically with the coupling at a fixed observation time.
This contrast measures unequal transfer between $|K_0\rangle$ and
$|K_1\rangle$: their weights are $1-\mathcal K$ and $\mathcal K$,
and the coherence-controlled probability current governs their
redistribution. To resolve the relative phase absent from $\mathcal K$,
the standard Bloch-vector representation of a normalized two-state
system reveals how the competition between mass and axial coupling
tilts the precession axes and shapes the helicity-dependent trajectories
in Fig.~\ref{fig:majorana_krylov_orbits}.
The vertical coordinate $Z_{\mathrm K}=1-2\mathcal K$ tracks population
transfer---the redistribution of basis-state occupation probabilities
familiar from Rabi oscillations in two-level systems
\cite{Rabi:1937rotation,Feynman:1957geometry}---while the transverse
coordinates resolve complex coherence. The common unit sphere makes
the absolute occupation ranges and the orbit orientations relative to
the precession axes directly comparable across masses and couplings;
these geometric features are not explicit in the enlarged current-plane
projections. Figure~\ref{fig:majorana_late_coherence} complements this
global view by resolving current reversals and helicity-dependent
transfer amplitudes that are less visible on the sphere.
The two helicities can retain different orbit offsets and transfer
amplitudes even as their late-time eigenfrequencies coincide.
Equal Krylov weights can also carry different relative phases and,
through Eq.~\eqref{MajoKrylovProbaCur}, different probability currents.
Thus equal spectra or occupations need not imply identical coherence
or subsequent transfer dynamics.
In the heavy-mass panels, rapidly reversing currents produce only
small occupation excursions while the relative phase keeps rotating:
a nearly constant Krylov complexity does not mean that the pair state
has stopped evolving.

These results concern independent Gaussian pairs on a prescribed
slow-roll background with a fixed canonical preparation. The field
has infinitely many momentum modes, while each pairing block studied
here remains two dimensional. Its mode-resolved complexity is not
automatically the Lanczos complexity of the full many-mode state
under the total Hamiltonian, and bounded pair motion alone does not
diagnose many-body scrambling. Connecting these pair dynamics to cosmological observables requires
ultraviolet-admissible initial data, renormalized correlators,
inflaton interactions, metric perturbations, and background
backreaction. A single equal-time power spectrum does not reconstruct
a quantum state \cite{Martin:2015discord}. Couplings between
$\delta\phi$ and fermion bilinears allow produced fermions to source
inflaton fluctuations and modify the primordial scalar power spectrum
\cite{Adshead:2018phenomenology,Roberts:2021reviving}.
Future work should evaluate the resulting renormalized inflaton
two-point function for the evolved Majorana state. This would test
whether the coherent Krylov transfer and helicity asymmetry found
here leave spectral signatures after integrating over interaction
times and fermion momenta and summing over helicities. A helicity bias also need not produce a large tensor polarization,
as shown for fermion-sourced gravitational waves during axion
inflation \cite{Adshead:2019aac}.
Departures from slow roll and reheating provide tests
of the persistence of helicity memory; interactions would also couple
the pair sectors.

The helicity asymmetry also motivates a connection to leptogenesis.
In an axion--neutrino model, an inflationary helicity bias becomes a
lepton asymmetry as the Higgs condensate decays
\cite{Adshead:2015leptogenesis}.
Our $\Delta\mathcal K$ measures a fixed-basis weight contrast and does
not by itself establish a lepton asymmetry. For a self-conjugate
Majorana field, helicity labels alone do not define particle and
antiparticle charges.
A neutrino-sector extension should specify the lepton-number-violating
interactions and match the evolved pair state to physical helicity
densities and charge correlators.
After matching to the reheating plasma, helicity-resolved kinetic
equations could track charge transfer and washout
\cite{Ghiglieri:2017gjz}, together with electroweak sphaleron conversion
into baryon number \cite{Harvey:1990qw}.
This would test whether the coherent transfer and phase history found
here influence the surviving matter asymmetry.
Future work could also use prescribed time profiles of the axial
background to study control pulses and protocols analogous to qubit
control \cite{Oliver:2005interferometry}, and evaluate transfer
fidelity, transfer time, and sensitivity to pulse variations.
Beyond FLRW, Bianchi~I expansion
\cite{Bhoonah:2018anisotropic} and time-dependent collapse geometries
provide further settings, where spin or momentum mixing requires
larger Krylov spaces rather than an assumed two-state closure.

\section{Acknowledgments}

This work is supported by the National Key Research and Development Program of China (Grants No. 2021YFC2203004 and No. 2021YFA0718304), the National Natural Science Foundation of China (Grants No. 12422502, 12547110, 12588101, 12235019, 12447101, 12535002, 12505076, and 12475104), and the Ningbo Science \& Technology Bureau (Program Grant No. 2024DJRC010009). Aichen was also supported by the China Scholarship Council (CSC) under Grant No. 202008620074.

\bibliographystyle{apsrev4-1}
\bibliography{bibliography}
\onecolumngrid
\appendix

\section{Canonical helicity construction and Krylov closure\label{QuadHamiHeli}}

This appendix supplies the canonical construction underlying
Eq.~\eqref{QuadraHamilTimeHelicity} and the fixed two-site basis used
in Sec.~\ref{MajoPairKrylDyna}. The transformation acts directly on
the two-component Majorana spinor field $\chi_{\mathrm{I}}$ and its
conjugate momentum
$\pi_{(\chi)}^{\mathrm{J}}=\text{i}\chi_{\dot{\mathrm{I}}}^{\dagger}
(\bar{\sigma}^{0})^{\dot{\mathrm{I}}\mathrm{J}}$.
The undotted spinor indices $\mathrm{I},\mathrm{J}=1,2$ and the
dotted indices $\dot{\mathrm{I}},\dot{\mathrm{J}}=\dot{1},\dot{2}$
correspond to the $(\boldsymbol{\frac{1}{2}},\boldsymbol{0})$ and
$(\boldsymbol{0},\boldsymbol{\frac{1}{2}})$ representations,
respectively \cite{Dreiner:2008tw,Lee:2026fpg,Li:2026bxt}.
No explicit mode expansion is introduced at this stage.
Further details of the covariant Lagrangian and its expansion in an
FLRW background are given in Ref.~\cite{Li:2026bxt}. To avoid
repeating these calculations and proceed directly to the central
problem of this work, we start from the Hamiltonian operator.

\subsection{Direct field-to-helicity transformation}
\label{DireFielToHeliTran}

We adopt the Fourier convention
$\hat\chi_{\mathrm J}(\tau,\boldsymbol x)
=\int \frac{d^3 \boldsymbol{k}}{(2\pi)^3}\,\text{e}^{\text{i}\boldsymbol k\cdot\boldsymbol x}
\hat\chi_{\mathrm J,\boldsymbol k}(\tau)$,
with the same convention for $\hat\pi_{(\chi)}^{\mathrm J}$.
Using the spinor conventions of Appendix~A of Ref.~\cite{Li:2026bxt},
we write the Hermitian momentum-space Hamiltonian as
\begin{small}
	\begin{align}
		\label{MajoQuadraHamilField}
		&\hat{H}_{\text{(Majo)}}(\tau)\!=\!\int_{\mathbb{R}^{3}}\frac{d^{3}\boldsymbol{k}}{(2\pi)^{3}}\big\{\frac{1}{2}\big(\hat{\chi}_{\dot{\mathrm{I}},\boldsymbol{k}}^{\dagger}(\boldsymbol{k}\cdot\bar{\boldsymbol{\sigma}})^{\dot{\mathrm{I}}\mathrm{J}}\hat{\chi}_{\mathrm{J},\boldsymbol{k}}+\!\mathrm{h.c.}\big)+\frac{a(\tau)m}{2}\big(\hat{\chi}_{\boldsymbol{k}}^{\mathrm{I}}\hat{\chi}_{\mathrm{I},-\boldsymbol{k}}+\!\mathrm{h.c.}\big)+\frac{C_{\mathrm{A-F}}\bar{\phi}^{\prime}(\tau)}{2f}\big(\text{i}\hat{\pi}_{(\chi),-\boldsymbol{k}}^{\mathrm{J}}\hat{\chi}_{\mathrm{J},\boldsymbol{k}}+\!\mathrm{h.c.}\big)\big\}.
	\end{align}
\end{small}
For each representative $\boldsymbol k\in\mathbb R^{3+}$, we define
the canonical operators directly as
\begin{align}
	\label{MajoHeliAnni}
	\hat a_{\boldsymbol k}^{(s)}(\tau)
	&=\frac{1}{\sqrt2}\left(
	\xi_{s,\dot{\mathrm I}}^\dagger(\tilde{\boldsymbol k})
	(\bar\sigma^0)^{\dot{\mathrm I}\mathrm J}
	\hat\chi_{\mathrm J,\boldsymbol k}(\tau)
	-\text{i}\hat\pi_{(\chi),\boldsymbol k}^{\mathrm J}(\tau)
	\xi_{s,\mathrm J}(-\tilde{\boldsymbol k})\right),
	\\
	\label{MajoHeliCreat}
	\hat a_{-\boldsymbol k}^{(s)\dagger}(\tau)
	&=\frac{1}{\sqrt2}\left(
	-\xi_{s,\dot{\mathrm I}}^\dagger(\tilde{\boldsymbol k})
	(\bar\sigma^0)^{\dot{\mathrm I}\mathrm J}
	\hat\chi_{\mathrm J,\boldsymbol k}(\tau)
	-\text{i}\hat\pi_{(\chi),\boldsymbol k}^{\mathrm J}(\tau)
	\xi_{s,\mathrm J}(-\tilde{\boldsymbol k})\right).
\end{align}
Here $\tilde{\boldsymbol k}=\boldsymbol k/k$ and $s=\pm1/2$.
The operators at the opposite momentum are fixed by Hermitian
conjugation of these pairwise definitions. Completeness of the
helicity eigenspinors gives the inverse relations
\begin{align}
	\label{MajoHeliInverseField}
	\hat\chi_{\mathrm J,\boldsymbol k}(\tau)
	&=\frac{1}{\sqrt2}\sum_s\xi_{s,\mathrm J}(\tilde{\boldsymbol k})
	\left(\hat a_{\boldsymbol k}^{(s)}(\tau)
	-\hat a_{-\boldsymbol k}^{(s)\dagger}(\tau)\right),\\
	\label{MajoHeliInverseConju}
	\hat\pi_{(\chi),\boldsymbol k}^{\mathrm J}(\tau)
	&=\frac{\text{i}}{\sqrt2}\sum_s
	\left(\hat a_{\boldsymbol k}^{(s)}(\tau)
	+\hat a_{-\boldsymbol k}^{(s)\dagger}(\tau)\right)
	\xi_{s,\dot{\mathrm I}}^\dagger(-\tilde{\boldsymbol k})
	(\bar\sigma^0)^{\dot{\mathrm I}\mathrm J}.
\end{align}
Substituting Eqs.~\eqref{MajoHeliInverseField} and
\eqref{MajoHeliInverseConju}, together with their Hermitian conjugates,
into Eq.~\eqref{MajoQuadraHamilField}, and using the completeness
and helicity identities in Appendix~A of Ref.~\cite{Li:2026bxt},
we obtain
\begin{small}
	\begin{align}
		\nonumber
		\hat{H}_{\text{(Majo)}}(\tau)&=\sum_{s=\pm\frac{1}{2}}\int_{\mathbb{R}^{3+}}\frac{d^{3}\boldsymbol{k}}{(2\pi)^{3}}\big\{ ma(\tau)\big(\hat{a}_{-\boldsymbol{k}}^{(s)\dagger}(\tau)\hat{a}_{-\boldsymbol{k}}^{(s)}(\tau)-\hat{a}_{\boldsymbol{k}}^{(s)}(\tau)\hat{a}_{\boldsymbol{k}}^{(s)\dagger}(\tau)\big)\\
		\label{MajoQuadraHamilDynaHeli}
		&-(2ks+\frac{C_{\mathrm{A-F}}\bar{\phi}^{\prime}(\tau)}{f})\big(\hat{a}_{-\boldsymbol{k}}^{(s)\dagger}(\tau)\hat{a}_{\boldsymbol{k}}^{(s)\dagger}(\tau)+\hat{a}_{\boldsymbol{k}}^{(s)}(\tau)\hat{a}_{-\boldsymbol{k}}^{(s)}(\tau)\big)\big\}.
	\end{align}
\end{small}This result is equivalent to Eq.~\eqref{QuadraHamilTimeHelicity},
which expresses the Hamiltonian in terms of the $\mathfrak{su}(2)$
generators. Each $(\boldsymbol k,-\boldsymbol k)$ pair is counted once.

\subsection{Canonical relations and two-site closure}
\label{CanoRelaAndTwoSiteClos}

All field operators in the following canonical relations are
evaluated at the same time $\tau$. We suppress this common time
argument:
\begin{align}
	\{\hat\chi_{\mathrm I,\boldsymbol p},
	\hat\pi_{(\chi),\boldsymbol q}^{\mathrm J}\}
	&=\text{i}(2\pi)^3\delta_{\mathrm I}^{\mathrm J}
	\delta^{(3)}(\boldsymbol p+\boldsymbol q),
	\notag\\
	\{\hat\chi,\hat\chi\}&=\{\hat\pi_{(\chi)},\hat\pi_{(\chi)}\}=0.
\end{align}The second line also suppresses the momentum labels and spinor
indices. Substituting these relations into
Eqs.~\eqref{MajoHeliAnni} and \eqref{MajoHeliCreat}, and using
helicity orthonormality, gives the canonical operator relations
below. Here $\boldsymbol{p},\boldsymbol{q}\in\mathbb{R}^{3+}$
label independent momentum-pair representatives:
\begin{align}
	\label{MajoHeliCreaAnniTime}
	\{\hat{a}_{\boldsymbol{p}}^{(s)}(\tau),\hat{a}_{\boldsymbol{q}}^{(s')\dagger}(\tau)\}&=\{\hat{a}_{-\boldsymbol{q}}^{(s)}(\tau),\hat{a}_{-\boldsymbol{p}}^{(s')\dagger}(\tau)\}=(2\pi)^{3}\delta^{ss'}\delta^{(3)}(\boldsymbol{p}-\boldsymbol{q}),\\
	\{\hat{a}_{\boldsymbol{p}}^{(s)}(\tau),\hat{a}_{\boldsymbol{q}}^{(s')}(\tau)\}&=\{\hat{a}_{-\boldsymbol{p}}^{(s)}(\tau),\hat{a}_{-\boldsymbol{q}}^{(s')}(\tau)\}=\{\hat{a}_{\boldsymbol{p}}^{(s)\dagger}(\tau),\hat{a}_{\boldsymbol{q}}^{(s')\dagger}(\tau)\}=\{\hat{a}_{-\boldsymbol{p}}^{(s)\dagger}(\tau),\hat{a}_{-\boldsymbol{q}}^{(s')\dagger}(\tau)\}=...=0.
\end{align}The ellipsis in the second line denotes all remaining independent
anticommutator combinations beyond those explicitly written in
the first and second lines. It includes combinations with opposite
signs of the momentum labels. These additional combinations vanish
for the representatives specified above. The nonzero relations
in the first line also hold with the operator order reversed,
since the anticommutator is symmetric. The transformations in
Eqs.~\eqref{MajoHeliAnni} and \eqref{MajoHeliCreat} therefore
preserve all canonical anticommutation relations at any time $\tau$.

In the fixed basis of Eq.~\eqref{MajoFixKrylovBasis}, the
Schr\"odinger-picture generators are evaluated at $\tau_0$.
Their actions are
\begin{align}
	\nonumber
	&\hat{J}_{z,\boldsymbol{p}}^{(s)}(\tau_{0})|K_{0}^{(s')}\rangle_{\boldsymbol{k},-\boldsymbol{k}}=-\tfrac{1}{2}(2\pi)^{3}\delta^{3}(\boldsymbol{p}-\boldsymbol{k})\delta^{s^{\prime}s}|K_{0}^{(s')}\rangle_{\boldsymbol{k},-\boldsymbol{k}},\\
	\nonumber
	&\hat{J}_{z,\boldsymbol{p}}^{(s)}(\tau_{0})|K_{1}^{(s')}\rangle_{\boldsymbol{k},-\boldsymbol{k}}=+\tfrac{1}{2}(2\pi)^{3}\delta^{3}(\boldsymbol{p}-\boldsymbol{k})\delta^{s^{\prime}s}|K_{1}^{(s')}\rangle_{\boldsymbol{k},-\boldsymbol{k}},\\
	\nonumber
	&\hat{J}_{+,\boldsymbol{p}}^{(s)}(\tau_{0})|K_{0}^{(s')}\rangle_{\boldsymbol{k},-\boldsymbol{k}}=\eta_{s}(2\pi)^{3}\delta^{3}(\boldsymbol{p}-\boldsymbol{k})\delta^{s^{\prime}s}|K_{1}^{(s')}\rangle_{\boldsymbol{k},-\boldsymbol{k}},\\
	\nonumber
	&\hat{J}_{-,\boldsymbol{p}}^{(s)}(\tau_{0})|K_{1}^{(s')}\rangle_{\boldsymbol{k},-\boldsymbol{k}}=\eta_{s}(2\pi)^{3}\delta^{3}(\boldsymbol{p}-\boldsymbol{k})\delta^{s^{\prime}s}|K_{0}^{(s')}\rangle_{\boldsymbol{k},-\boldsymbol{k}},\\
	\nonumber
	&\hat{J}_{+,\boldsymbol{p}}^{(s)}(\tau_{0})|K_{1}^{(s')}\rangle_{\boldsymbol{k},-\boldsymbol{k}}=\hat{J}_{-,\boldsymbol{p}}^{(s)}(\tau_{0})|K_{0}^{(s')}\rangle_{\boldsymbol{k},-\boldsymbol{k}}=0.
\end{align}The delta functions select the matching momentum and helicity,
$\boldsymbol{p}=\boldsymbol{k}$ and $s=s'$. The last line shows
that the raising operator annihilates the one-pair state and the
lowering operator annihilates the vacuum. These actions leave the
two-state sector invariant. The singly occupied states decouple from it.

For a matching sector, the component of
$\hat H_S(\tau_0)|K_{0}^{(s)}\rangle_{\boldsymbol{k},-\boldsymbol{k}}$
orthogonal to the seed is proportional to
$\hat{J}_{+,\boldsymbol{k}}^{(s)}(\tau_0)
|K_{0}^{(s)}\rangle_{\boldsymbol{k},-\boldsymbol{k}}$,
with coefficient $-(2ks+C_{\mathrm{A-F}}\bar\phi'(\tau_0)/f)$.
Its normalization fixes the basis phase $\eta_s$ and gives the
positive initial Lanczos coefficient
$b_1=|2ks+C_{\mathrm{A-F}}\bar\phi'(\tau_0)/f|$.
The vanishing action of
$\hat{J}_{+,\boldsymbol{k}}^{(s)}(\tau_0)$ on
$|K_{1}^{(s)}\rangle_{\boldsymbol{k},-\boldsymbol{k}}$
then gives $b_2=0$
\cite{Balasubramanian:2022tpr,Gautam:2023hhk}.
These generator actions yield Eq.~\eqref{ComplexAmpliODE}.
No additional basis-derivative term arises because the Krylov basis
is independent of time. Both the basis and $\eta_s$ remain fixed
when the hopping passes through zero.

\section{Consistency with the Majorana mode equations}
\label{ModeEomsChec}

We now check that the directly constructed Hamiltonian generates
the same field dynamics as the mode expansion in
Ref.~\cite{Li:2026bxt}. This check fixes the signs and normalization
without using mode functions to construct the Hamiltonian.
We use $\hat O_H=\hat U^\dagger\hat O_S\hat U$ and
$\text{i}\hat U'=\hat H_S\hat U$, hence
\begin{equation}
	\text{i}\frac{\partial\hat O_H}{\partial\tau}
	=[\hat O_H,\hat H_H].
	\label{MajoHeisConv}
\end{equation}
The ordinary commutator identity
$[AB,C]=A[B,C]+[A,C]B$ can equivalently be written, for fermionic
$A,B,C$, as $[AB,C]=A\{B,C\}-\{A,C\}B$.
For the following equal-time identities,
$\boldsymbol{p},\boldsymbol{k}\in\mathbb{R}^{3+}$ label independent
momentum-pair representatives, and the common time argument is omitted.
The canonical relations in Eq.~\eqref{MajoHeliCreaAnniTime} give
\begin{align}
 [\hat a_{-\boldsymbol{p}}^{(s')\dagger}
  \hat a_{\boldsymbol{p}}^{(s')\dagger},
  \hat a_{\boldsymbol{k}}^{(s)}]
 &=\hat a_{-\boldsymbol{p}}^{(s')\dagger}
   \{\hat a_{\boldsymbol{p}}^{(s')\dagger},
     \hat a_{\boldsymbol{k}}^{(s)}\}\notag\\
 &\quad-\{\hat a_{-\boldsymbol{p}}^{(s')\dagger},
           \hat a_{\boldsymbol{k}}^{(s)}\}
   \hat a_{\boldsymbol{p}}^{(s')\dagger}\notag\\
 &=(2\pi)^3\delta^{ss'}\delta^3(\boldsymbol{k}-\boldsymbol{p})
   \hat a_{-\boldsymbol{k}}^{(s)\dagger},\notag\\[2pt]
 [\hat a_{\boldsymbol{p}}^{(s')}
  \hat a_{-\boldsymbol{p}}^{(s')},
  \hat a_{-\boldsymbol{k}}^{(s)\dagger}]
 &=\hat a_{\boldsymbol{p}}^{(s')}
   \{\hat a_{-\boldsymbol{p}}^{(s')},
     \hat a_{-\boldsymbol{k}}^{(s)\dagger}\}\notag\\
 &\quad-\{\hat a_{\boldsymbol{p}}^{(s')},
           \hat a_{-\boldsymbol{k}}^{(s)\dagger}\}
   \hat a_{-\boldsymbol{p}}^{(s')}\notag\\
 &=(2\pi)^3\delta^{ss'}\delta^3(\boldsymbol{k}-\boldsymbol{p})
   \hat a_{\boldsymbol{k}}^{(s)}.
 \label{MajoPairComm}
\end{align}
The mixed-sign contractions vanish for these independent representatives.
The same canonical relations give
$[\hat J_{z,\boldsymbol{p}}^{(s')},\hat a_{\boldsymbol{k}}^{(s)}]
=-\tfrac12(2\pi)^3\delta^{ss'}\delta^3(\boldsymbol{k}-\boldsymbol{p})
\hat a_{\boldsymbol{k}}^{(s)}$
and
$[\hat J_{z,\boldsymbol{p}}^{(s')},\hat a_{-\boldsymbol{k}}^{(s)\dagger}]
=\tfrac12(2\pi)^3\delta^{ss'}\delta^3(\boldsymbol{k}-\boldsymbol{p})
\hat a_{-\boldsymbol{k}}^{(s)\dagger}$.
The delta functions select $\boldsymbol{p}=\boldsymbol{k}$ and $s'=s$,
so the surviving operators have been written with labels
$\boldsymbol{k},s$. These factors perform the momentum integral and
helicity sum in Eq.~\eqref{QuadraHamilTimeHelicity}, yielding
\begin{equation}
	\text{i}\frac{\partial}{\partial\tau}
	\begin{pmatrix}\hat a_{\boldsymbol k}^{(s)}(\tau)\\
		\hat a_{-\boldsymbol k}^{(s)\dagger}(\tau)\end{pmatrix}
	=\begin{pmatrix}
		ma&2sk+\dfrac{C_{\mathrm{A-F}}\bar\phi'}{f}\\
		2sk+\dfrac{C_{\mathrm{A-F}}\bar\phi'}{f}&-ma
	\end{pmatrix}
	\begin{pmatrix}\hat a_{\boldsymbol k}^{(s)}(\tau)\\
		\hat a_{-\boldsymbol k}^{(s)\dagger}(\tau)\end{pmatrix}.
	\label{MajoAHeis}
\end{equation}

To compare with Ref.~\cite{Li:2026bxt}, use its fixed operators
$\hat a_{\boldsymbol k}^{(s)}(\tau_0)$ and
$\hat a_{-\boldsymbol k}^{(s)\dagger}(\tau_0)$, where $\tau_0$
labels the slice defining the Bunch--Davies (BD) vacuum,
$\hat a_{\boldsymbol k}^{(s)}(\tau_0)|0\rangle_{\rm BD}=0$.
The positive-frequency condition is imposed in the asymptotic
subhorizon region \cite{Bunch:1978yq,Adshead:2015kza}.
Operators carrying $\tau_0$ in the following mode expansion denote
this BD basis, following the notation of Ref.~\cite{Li:2026bxt};
they need not coincide with the canonical field projections
of Eqs.~\eqref{MajoHeliAnni} and \eqref{MajoHeliCreat} evaluated at $\tau_0$.
The comparison therefore does not change the canonical initial state
used for the numerical results.

With the Fourier and spinor conventions of Eqs.~(B2)--(B5) and
Appendix~C of Ref.~\cite{Li:2026bxt},
\begin{align}
	\hat\chi_{\mathrm J,\boldsymbol k}(\tau)
	&=\sum_s\big[
	X_k^{(s)}(\tau)\xi_{s,\mathrm J}(\tilde{\boldsymbol k})
	\hat a_{\boldsymbol k}^{(s)}(\tau_0)
	+Y_k^{(s)}(\tau)\xi_{s,\mathrm J}^\dagger(-\tilde{\boldsymbol k})
	\hat a_{-\boldsymbol k}^{(s)\dagger}(\tau_0)\big],
	\notag\\
	\hat\chi^\dagger_{\dot{\mathrm I},-\boldsymbol k}(\tau)
	&=\sum_s\big[
	X_k^{(s)*}(\tau)\xi_{s,\dot{\mathrm I}}^\dagger(-\tilde{\boldsymbol k})
	\hat a_{-\boldsymbol k}^{(s)\dagger}(\tau_0)
	+Y_k^{(s)*}(\tau)\xi_{s,\dot{\mathrm I}}(\tilde{\boldsymbol k})
	\hat a_{\boldsymbol k}^{(s)}(\tau_0)\big].
	\label{MajoOldModeExpa}
\end{align}
Here $\hat\chi^\dagger_{\dot{\mathrm I},-\boldsymbol k}$ is the
Hermitian conjugate of $\hat\chi_{\mathrm I,-\boldsymbol k}$;
the opposite momentum in the field--momentum relation follows
from the Fourier convention in Appendix~\ref{QuadHamiHeli}.
The required contractions are
\begin{align}
	\xi_{s,\dot{\mathrm I}}^\dagger(\tilde{\boldsymbol k})
	(\bar\sigma^0)^{\dot{\mathrm I}\mathrm J}
	\xi_{s',\mathrm J}(\tilde{\boldsymbol k})
	&=\delta_{ss'},
	\notag\\
	\xi_{s,\dot{\mathrm I}}^\dagger(-\tilde{\boldsymbol k})
	(\bar\sigma^0)^{\dot{\mathrm I}\mathrm J}
	\xi_{s',\mathrm J}(-\tilde{\boldsymbol k})
	&=\delta_{ss'},
	\notag\\
	\xi_{s,\dot{\mathrm I}}^\dagger(\tilde{\boldsymbol k})
	(\bar\sigma^0)^{\dot{\mathrm I}\mathrm J}
	\xi_{s',\mathrm J}^\dagger(-\tilde{\boldsymbol k})
	&=-\delta_{ss'},
	\notag\\
	\xi_{s,\dot{\mathrm I}}(\tilde{\boldsymbol k})
	(\bar\sigma^0)^{\dot{\mathrm I}\mathrm J}
	\xi_{s',\mathrm J}(-\tilde{\boldsymbol k})
	&=\delta_{ss'}.
	\label{MajoModeSpinCont}
\end{align}
They are Eqs.~(A32), (A34), and (A36) of
Ref.~\cite{Li:2026bxt}; the full set of orthonormality,
completeness, and helicity identities is collected in its Appendix~A.
In particular, the minus sign in the third line follows from its
spinor-index and opposite-momentum conventions.

Substituting Eq.~\eqref{MajoOldModeExpa} into
Eqs.~\eqref{MajoHeliAnni} and \eqref{MajoHeliCreat}, and using
the conjugate-momentum relation and Fourier convention stated in
Appendix~\ref{QuadHamiHeli}, gives
\begin{equation}
	\begin{pmatrix}\hat a_{\boldsymbol k}^{(s)}(\tau)\\
		\hat a_{-\boldsymbol k}^{(s)\dagger}(\tau)\end{pmatrix}
	=\frac{1}{\sqrt2}
	\begin{pmatrix}
		X_k^{(s)}+Y_k^{(s)*}&X_k^{(s)*}-Y_k^{(s)}\\
		Y_k^{(s)*}-X_k^{(s)}&X_k^{(s)*}+Y_k^{(s)}
	\end{pmatrix}
	\begin{pmatrix}\hat a_{\boldsymbol k}^{(s)}(\tau_0)\\
		\hat a_{-\boldsymbol k}^{(s)\dagger}(\tau_0)\end{pmatrix}.
	\label{MajoModeNambMap}
\end{equation}
The scalar mode functions on the right depend on $\tau$.
Comparing the coefficients of the fixed BD annihilator in
Eq.~\eqref{MajoAHeis} yields
\begin{align}
	\text{i}\big(X_k^{(s)\prime}+Y_k^{(s)*\prime}\big)
	&=ma\big(X_k^{(s)}+Y_k^{(s)*}\big)
	+\left(2sk+\frac{C_{\mathrm{A-F}}\bar\phi'}{f}\right)
	\big(Y_k^{(s)*}-X_k^{(s)}\big),
	\notag\\
	\text{i}\big(Y_k^{(s)*\prime}-X_k^{(s)\prime}\big)
	&=\left(2sk+\frac{C_{\mathrm{A-F}}\bar\phi'}{f}\right)
	\big(X_k^{(s)}+Y_k^{(s)*}\big)
	-ma\big(Y_k^{(s)*}-X_k^{(s)}\big).
	\label{MajoModeCoefChec}
\end{align}
Taking their difference and sum, and conjugating the resulting
equation for $Y_k^{(s)*}$, gives
\begin{align}
	\text{i}X_k^{(s)\prime}(\tau)
	+\left(2sk+\frac{C_{\mathrm{A-F}}\bar\phi'(\tau)}{f}\right)
	X_k^{(s)}(\tau)
	&=ma(\tau)Y_k^{(s)*}(\tau),
	\notag\\
	\text{i}Y_k^{(s)\prime}(\tau)
	+\left(2sk+\frac{C_{\mathrm{A-F}}\bar\phi'(\tau)}{f}\right)
	Y_k^{(s)}(\tau)
	&=-ma(\tau)X_k^{(s)*}(\tau).
	\label{MajoRecoBEighBNine}
\end{align}
These are precisely Eqs.~(B8)--(B9) of Ref.~\cite{Li:2026bxt}.
Restoring its helicity eigenspinors gives Eqs.~(B6)--(B7), using
the identities quoted above and Eqs.~(A15)--(A17) of that reference.
Thus the direct canonical Hamiltonian reproduces the original
field dynamics, including its signs and overall normalization.

\section{Numerical implementation and analytic checks}
\label{NumeDeta}

This appendix specifies how the amplitudes generate
Figs.~\ref{fig:majorana_coupling_response}--\ref{fig:majorana_late_coherence}
and supplies checks of their numerical accuracy and limiting
geometry. The propagation starts from the same canonical preparation
in every case. The late-time approximation below is matched to
the evolved amplitudes without resetting the state.

\subsection{Background, figure scans, and numerical accuracy}
\label{BackFiguScanAndNumeAccu}

In reduced Planck units, we take $\epsilon=10^{-3}$,
$A_{\mathrm s}=2.1\times10^{-9}$, and $f=10^{-3}$.
At leading slow-roll order,
$H=\sqrt{8\pi^2\epsilon A_{\mathrm s}}=1.28766981\times10^{-5}$
and $\dot{\bar\phi}=-\sqrt{2\epsilon}H=-5.75863446\times10^{-7}$
are held constant. We use $k=0.1$,
$\tau_0=-10^4$, and $\tau_{\rm end}=-10^{-2}$, hence
$x_0=1000$, $x_{\rm end}=10^{-3}$, and
$N_{\rm end}=\ln(10^6)$. All figures use
$m/H\in\{0.01,1,100\}$ and both helicities. The coupling is varied
through $C_{\mathrm{A-F}}=f\vartheta/\sqrt{2\epsilon}$ at fixed
background. The figure-specific scans are
\begin{itemize}
	\item Figure~\ref{fig:majorana_coupling_response}: 801 equally
	spaced values $0\leq\vartheta\leq5$, with 6001 equally spaced
	e-fold samples over $10\geq x\geq10^{-3}$.
	\item Figure~\ref{fig:majorana_krylov_orbits}:
	$\vartheta=0,0.5,5$, with 20001 samples over the full evolution;
	the displayed sphere trajectories use $0.05\geq x\geq10^{-3}$.
	\item Figure~\ref{fig:majorana_late_coherence}:
	$\vartheta=0.1,1,5$, with 16001 samples over the final two e-folds.
\end{itemize}
The shorter displayed windows do not reset the state.
We integrate Eq.~\eqref{MajoKrylStatEvol} from
$N=0$ with $(\psi_{0,k}^{(s)},\psi_{1,k}^{(s)})=(1,0)$, using
DOP853 with relative and absolute tolerances $2\times10^{-11}$
and $2\times10^{-13}$. Dense output supplies the required samples.
Every plotted observable is formed from these two complex amplitudes.

The stored diagnostics give a maximum norm drift below
$5.6\times10^{-10}$ across the three figure scans. The discrete
trajectory scans also satisfy the unit-sphere constraint to within
$1.1\times10^{-9}$. For the heatmaps, selected independently
integrated trajectories agree in $\Delta\mathcal K$ to within
$2.3\times10^{-9}$; additional coupling-midpoint solves give a
maximum linear-interpolation discrepancy below $3.5\times10^{-3}$.
The zero-coupling helicity equality and coupling-reversal symmetry
provide separate checks of the asymmetry in
Fig.~\ref{fig:majorana_coupling_response}.

\subsection{Constant-axis limit and matched evolution}
\label{LateRota}

To support the geometric interpretation of
Sec.~\ref{CoheOrbi}, take $x\to0$ at fixed $m/H$ and
$\vartheta$. The dimensionless Hamiltonian tends to
\begin{equation}
	\mathsf h_\infty^{(s)}
	=\begin{pmatrix}-m/H&\eta_s\vartheta\\\eta_s\vartheta&m/H\end{pmatrix},
	\qquad
	(\mathsf h_\infty^{(s)})^2=\Omega_\infty^2\mathsf 1.
\end{equation}
For a finite-window check, match the numerical amplitudes at
$N_*=N_{\rm end}-0.5$, without resetting their preparation. The
constant-axis propagator gives
\begin{equation}
	\begin{pmatrix}\psi_{0,k}^{(s)}(N)\\\psi_{1,k}^{(s)}(N)\end{pmatrix}
	=\left[\cos\big(\Omega_\infty(N-N_*)\big)\mathsf 1
	-\frac{\text{i}\sin\big(\Omega_\infty(N-N_*)\big)}{\Omega_\infty}
	\mathsf h_\infty^{(s)}\right]
	\begin{pmatrix}\psi_{0,k}^{(s)}(N_*)\\\psi_{1,k}^{(s)}(N_*)\end{pmatrix}.
	\label{MajoLateAmplProp}
\end{equation}
This rotates the Krylov vector about
$\boldsymbol n_\infty^{(s)}$ through $2\Omega_\infty(N-N_*)$.
Its conserved axial projection $D_\parallel^{(s)}$ leaves a
perpendicular radius $\sqrt{1-[D_\parallel^{(s)}]^2}$.
Projecting onto $Z_{\mathrm K}=1-2\mathcal K$ yields
Eq.~\eqref{MajoLateCompAmpl} and
\begin{equation}
	\begin{aligned}
		\mathcal K_{\boldsymbol k}^{(s)}(N)
		&=\overline{\mathcal K}_{\boldsymbol k}^{(s)}
		+A_{\mathrm K,k}^{(s)}\cos(2\Omega_\infty N+\delta_k^{(s)})+o(1),\\
		\overline{\mathcal K}_{\boldsymbol k}^{(s)}
		&=\frac12\left(1+\frac{m/H}{\Omega_\infty}D_\parallel^{(s)}\right).
	\end{aligned}
	\label{MajoLateWeigSolu}
\end{equation}
Here $D_\parallel^{(s)}$ is the asymptotic projection and
$\delta_k^{(s)}$ is fixed by the preceding evolution. For an exactly
constant axis, the $o(1)$ term vanishes. Differentiation gives a
current peak $2\Omega_\infty A_{\mathrm K,k}^{(s)}$ over a complete
cycle. A shorter plotted window need not sample that full range.
These relations supplement the trajectory comparisons without
replacing their numerically evolved state orientation or phase.

For the eighteen cases in Fig.~\ref{fig:majorana_late_coherence},
the matched approximation differs from the full numerical Krylov
weight by at most $6.5\times10^{-4}$ over the final $0.5$ e-fold.
This restricted interval tests the limiting rotation; the figure
itself retains the residual momentum term throughout its two-e-fold
window. The limiting Hamiltonian controls the frequency and axis,
while the matched state retains the earlier helicity-dependent
evolution.

\end{document}